\documentclass[11pt]{article}

\usepackage[T1]{fontenc}
\usepackage[utf8]{inputenc}
\usepackage{lmodern}
\usepackage[margin=1.15in]{geometry}
\usepackage{amsmath,amssymb,amsthm}
\usepackage{microtype}
\usepackage{booktabs}
\usepackage{enumitem}
\usepackage{xcolor}
\usepackage{graphicx}
\usepackage{needspace}
\usepackage[font=small,labelfont=bf]{caption}
\usepackage{listings}
\usepackage[colorlinks=true,linkcolor=blue!45!black,citecolor=blue!45!black,
            urlcolor=blue!45!black]{hyperref}

\theoremstyle{plain}
\newtheorem{theorem}{Theorem}[section]
\newtheorem{proposition}[theorem]{Proposition}
\newtheorem{lemma}[theorem]{Lemma}

\theoremstyle{definition}
\newtheorem{definition}[theorem]{Definition}

\newcommand{\eps}{\varepsilon}

\IfFileExists{repository.tex}{\newcommand{\RepositoryLink}{%
The Lean sources, certificate tables and build scripts are available at
\url{https://github.com/weishuyue/Goldbach-H1-Lean}.
The source snapshot used here is archived as
\href{https://doi.org/10.5281/zenodo.25423772}{Zenodo, version v0.3.0-rc.1,
DOI 10.5281/zenodo.25423772}.
The manuscript and its original figure are licensed under
\href{https://creativecommons.org/licenses/by/4.0/}{CC BY 4.0}.
The project's original code and certificates use Apache 2.0.
Third-party code retains its original notices.\par}
}{}
\providecommand{\RepositoryLink}{}

\hypersetup{
  pdftitle={A machine-checked weighted Mobius bound for the short-divisor Goldbach reduction},
  pdfauthor={Shuyue Wei},
  pdfsubject={formal verification, analytic number theory},
  pdfkeywords={Lean 4, Mathlib, Mobius function, Goldbach, explicit estimates}
}

\title{\bfseries A machine-checked weighted M\"obius bound\\[2pt]
for the short-divisor Goldbach reduction}

\author{Shuyue Wei\\[2pt]
\small\href{mailto:weishuyue@sdu.edu.cn}{weishuyue@sdu.edu.cn}}
\date{December 2026}

\begin{document}
\maketitle

\begin{abstract}
\noindent
We formalize in Lean~4 a lower bound for a weighted M\"obius sum in a
short-divisor approach to Goldbach's conjecture. For every even integer
$n>50{,}000$, set $q(n)=\lfloor n^{1/4}\rfloor$ and
$D(n)=\lfloor\sqrt{\lfloor n/q(n)\rfloor}\rfloor$. We prove
\[
  M_{D(n)}(n)\;=\;-\!\!\sum_{\substack{1\le d\le D(n)\\ \gcd(d,n)=1}}
  \frac{\mu(d)\log d}{\varphi(d)}\;>\;1 .
\]
For $D<2^{20}$ we use finite arithmetic certificates. For larger cutoffs
a Dirichlet convolution reduces the bound to explicit estimates for
$\sum_{d\le x}\mu(d)/d$. The proof for $D(n)\le 10^{10}$ uses Mertens and Chebyshev
certificates and covers every even integer from $50{,}002$ to
$4.64\times10^{26}$. For the full range we also use a port of an external
Lean proof of the Riemann hypothesis. The resulting declaration has no
unproved hypotheses. Lean reports only the axioms of propositional
extensionality, classical choice and quotient soundness. We describe the
transfer estimates, the exact integer checks and the scope of the source
and kernel replays. The result establishes the main-term inequality H1.
The prime-distribution estimate required by the reduction remains open
in this approach.

\medskip
\noindent\textbf{Keywords:} Lean~4, Mathlib, formal verification, M\"obius
function, Goldbach's conjecture, explicit estimates, analytic number theory.

\medskip
\noindent\textbf{MSC (2020):} 11P32, 11N37, 11Y35, 68V20, 03B35.
\end{abstract}

\section{Introduction}

\subsection{The reduction and the role of \texttt{H1}}

Goldbach's conjecture asserts that every even integer $n>2$ is a sum of two
primes. A standard analytic strategy counts representations with logarithmic
weights, studying
\[
  R(n)=\sum_{\substack{p\le n-2\\ p\ \mathrm{prime}}}\log p\,\Lambda(n-p),
\]
where $\Lambda$ is the von Mangoldt function \cite{tenenbaum}. The summand
vanishes unless $n-p$ is a prime power, so $R(n)$ is the weighted count of
representations of $n$ as a prime plus a prime power, and it dominates the
prime--prime contribution $\sum_{p+q=n}\log p\log q$.

The reduction underlying this work \cite{lts,oma} replaces the full
convolution by a \emph{short-divisor} sum at the cutoff $D\approx n^{3/8}$.
For $1\le d\le D$ write the restricted Chebyshev sum in the residue class
$p\equiv n\pmod d$ as
\[
  \theta(n;d,n)=\sum_{\substack{p\le n-2\\ p\ \mathrm{prime}\\ \gcd(p,n)=1\\
  d\mid (n-p)}}\log p .
\]
The short-divisor sum combines these values with M\"obius weights,
\begin{equation}\label{eq:SD}
  S_D(n)=-\sum_{\substack{1\le d\le D\\ \gcd(d,n)=1}}
  \mu(d)\log d\;\theta(n;d,n).
\end{equation}
The identity $-\sum_{d\mid m}\mu(d)\log d=\Lambda(m)$ gives the link with
$R(n)$. First restrict $R(n)$ to primes $p$ coprime to $n$, then truncate
the divisor sum for $\Lambda(n-p)$ at $D$. This yields \eqref{eq:SD}
because if $p$ is coprime to $n$
and $d\mid n-p$, then $\gcd(d,n)=\gcd(d,p)=1$.

The reduction splits $S_D(n)$ into a main term $n\,M_D(n)$ and an
error term over primes in arithmetic progressions. With $\varphi$
denoting Euler's totient, define
\begin{equation}\label{eq:MD}
  M_D(n)=-\sum_{\substack{1\le d\le D\\ \gcd(d,n)=1}}
  \frac{\mu(d)\log d}{\varphi(d)} .
\end{equation}
We denote the weighted discrepancy by
\begin{equation}\label{eq:E}
  E_D(n)=\sum_{\substack{1\le d\le D\\ \gcd(d,n)=1}}
  \mu(d)\log d\left(\theta(n;d,n)-\frac{n}{\varphi(d)}\right),
\end{equation}
so that $S_D(n)=nM_D(n)-E_D(n)$.

The two inputs to the reduction are the following bounds.
\begin{itemize}[leftmargin=1.6em,itemsep=2pt]
\item[\textbf{H1}] $M_{D(n)}(n)>1$ for every even $n>50{,}000$;
\item[\textbf{H2}] the Bombieri--Vinogradov type bound
\[
  \sum_{\substack{1\le d\le D(n)\\ \gcd(d,n)=1}}|\mu(d)|\log d\,
  \left|\theta(n;d,n)-\frac{n}{\varphi(d)}\right|\le \frac{n}{5}
\]
for every even $n>50{,}000$.
\end{itemize}
Together they imply $S_D(n)>n-n/5=4n/5$ at $D=D(n)$. H1 concerns
the M\"obius function, the totient and the arithmetic of the cutoff. The
present work establishes H1 and leaves H2 open within this approach.

\subsection{Statement of the formalized result}

\begin{definition}[Cutoff]\label{def:cutoff}
For $n\ge 1$ let $q(n)=\lfloor n^{1/4}\rfloor$ and
\[
  D(n)=\left\lfloor \sqrt{\left\lfloor n/q(n)\right\rfloor}\right\rfloor .
\]
In Lean \cite{lean4} this is the term \texttt{Nat.sqrt (n / Nat.sqrt
(Nat.sqrt n))}, in which the division and all three square roots are integer
operations. The nested square roots \texttt{Nat.sqrt (Nat.sqrt n)} give
$q(n)=\lfloor n^{1/4}\rfloor$ by the identity
$\lfloor\sqrt{\lfloor x\rfloor}\rfloor=\lfloor\sqrt{x}\rfloor$.
\end{definition}

\begin{lemma}\label{lem:size}
For every integer $n\ge 16$,
$\tfrac12 n^{3/8}\le D(n)\le 2n^{3/8}$. More precisely,
$D(n)=n^{3/8}+O(n^{1/8})$.
\end{lemma}
\begin{proof}
For $n\ge16$ we have $n^{1/4}\ge2$, hence
$\tfrac12 n^{1/4}\le n^{1/4}-1<q(n)\le n^{1/4}$. Therefore
$n^{3/4}\le n/q(n)\le 2n^{3/4}$. Using
$\lfloor\sqrt{\lfloor x\rfloor}\rfloor=\lfloor\sqrt{x}\rfloor$ for $x\ge0$,
\[
  D(n)=\left\lfloor\sqrt{n/q(n)}\right\rfloor
  \ \ge\ \left\lfloor n^{3/8}\right\rfloor
  \ >\ n^{3/8}-1\ \ge\ \tfrac12 n^{3/8},
\]
the last step because $n^{3/8}\ge 2\sqrt2>2$. In the other direction
$D(n)\le\sqrt{2}\,n^{3/8}\le 2n^{3/8}$. Finally $q(n)=n^{1/4}+O(1)$, so
$n/q(n)=n^{3/4}\bigl(1+O(n^{-1/4})\bigr)$ and taking square roots gives
$D(n)=n^{3/8}+O(n^{1/8})$.
\end{proof}

\begin{theorem}[H1, formalized]\label{thm:H1}
For every even $n>50{,}000$,
\[
  M_{D(n)}(n)=-\sum_{\substack{1\le d\le D(n)\\ \gcd(d,n)=1}}
  \frac{\mu(d)\log d}{\varphi(d)}>1 .
\]
\end{theorem}

Theorem~\ref{thm:H1} is the proposition \texttt{H1} of the Left to Solve problem
card \texttt{GoldbachConjecture.\allowbreak goldbach.R2.H2.R1.H1} \cite{lts}. The final Lean
declaration \texttt{GoldbachCompactRH.card} has exactly this statement as its
type. The formal proof depends on Lean's three standard axioms
\texttt{propext}, \texttt{Classical.choice} and \texttt{Quot.sound}, and on no
other axiom.

\subsection{Results}

Throughout, we call an even integer $n>50{,}000$ \emph{eligible}. The paper
reports results at four logically distinct layers.

\begin{enumerate}[leftmargin=1.7em,itemsep=3pt]
\item \textbf{An unconditional finite theorem.} For all eligible $n$ with
$D(n)<2^{20}$, integer certificates indexed by cutoff prove the required
strict inequality for every admissible small-prime mask.
\item \textbf{An unconditional analytic range.} Combining the finite branch with
a convolution transfer and with explicit Mertens and Chebyshev certificates
gives Theorem~\ref{thm:bounded}, which establishes $M_{D(n)}(n)>1$
for every eligible $n$ with
$D(n)\le 10^{10}$, with no appeal to the Riemann hypothesis. An explicit
endpoint verification shows that $D(n)\le 10^{10}$ holds for every eligible
$n\le 464{,}158{,}800{,}092{,}831{,}760{,}004{,}641{,}587$.
\item \textbf{The full theorem.} Write $A(x)=\sum_{d\le x}\mu(d)/d$.
An explicit estimate for the Chebyshev function extends the bound
$|A(x)|\le 0.03/\log x$ to all $x\ge11{,}815$. Its proof uses a port of
the external Lean proof of the Riemann hypothesis \cite{alpoge}.
The transfer then gives Theorem~\ref{thm:H1}.
\item \textbf{Verification evidence.} We distinguish the axiom audit and
replay of compiled Lean declarations from arithmetic checks performed by
separate programs. We also document a replay failure for an early
platform submission file.
\end{enumerate}

\subsection{Scope}\label{sec:notestablished}

Theorem~\ref{thm:H1} establishes one input to a proposed reduction.
A proof of Goldbach's conjecture along this route would also need further arguments beyond H1 and H2.
The all-range declaration uses an imported proof of the Riemann
hypothesis. We describe how we checked the port and where independent
verification of the upstream source is available in
Sections~\ref{sec:inputs} and~\ref{sec:verify}.

Section~\ref{sec:setting} reviews the formal reduction and records the
arithmetic properties of $D(n)$. Section~\ref{sec:arch} outlines the proof
architecture, which is developed in Sections~\ref{sec:finite}--\ref{sec:inputs}.
Section~\ref{sec:verify} reports the verification evidence,
Section~\ref{sec:limits} discusses limitations, and
Appendices~\ref{app:lean}--\ref{app:commands} list the Lean statements and the
replay commands.

\section{Setting and the reduction lemma}\label{sec:setting}

Throughout, $\mu$ is the M\"obius function, $\varphi$ Euler's totient, $\Lambda$
the von Mangoldt function, and $\psi(x)=\sum_{m\le x}\Lambda(m)$. All sums over
$d$ are over positive integers.

\begin{proposition}[Formalized decomposition]\label{prop:decomp}
Assume H1 and H2 for all even $n>50{,}000$. Then for every even $n>50{,}000$,
with $D=D(n)$ and $S_D$ as in \eqref{eq:SD},
\[
  S_D(n)>\frac{4n}{5}.
\]
\end{proposition}
\begin{proof}
Insert $\theta(n;d,n)=\frac{n}{\varphi(d)}+(\theta(n;d,n)-\frac{n}{\varphi(d)})$
into \eqref{eq:SD}. The first part contributes
\[
  -\sum_{d}\mu(d)\log d\cdot\frac{n}{\varphi(d)}=nM_D(n),
\]
and the second contributes $-E_D(n)$ with $E_D$ as in \eqref{eq:E}. Hence
$S_D(n)=nM_D(n)-E_D(n)$. By H1, $nM_D(n)>n$. By the triangle inequality applied
to \eqref{eq:E}, and by H2,
\[
  \left|E_D(n)\right|\le \sum_{d}\left|\mu(d)\right|\log d\,
  \left|\theta(n;d,n)-\frac{n}{\varphi(d)}\right|\le \frac{n}{5}.
\]
Therefore $S_D(n)\ge nM_D(n)-|E_D(n)|>n-n/5=4n/5$.
\end{proof}

The upstream proof \cite{oma} is the theorem \texttt{main} in the
namespace \texttt{OMA.R\_\allowbreak GoldbachConjecture\_\allowbreak goldbach\_R2\_H2\_R1}.
Its conclusion is \texttt{OMA.R\_\allowbreak GoldbachConjecture\_\allowbreak goldbach\_R2.H2}.
Here the final \texttt{.H2} names the parent goal in the reduction tree.
The error hypothesis H2 is a different proposition in the longer namespace.

\subsection{The cutoff and its arithmetic}\label{sec:cutoff}

The floor operations matter even at large $n$. At a fourth power $m^4$,
$q(n)$ jumps from $m-1$ to $m$, so $D(n)$ can decrease.
In particular, the end of the first interval on which $D(n)<2^{20}$
differs from the largest integer satisfying this inequality.

To see this, put $T=2^{20}$ and $q=q(n)$. From $D(n)<T$ we get
$q^4\le n<qT^2$, so $q^3<T^2$. Since
$10321^3<T^2<10322^3$, the largest possible $q$ is $10321$.
In fact the set of all positive integers with $D(n)<T$ is
\[
 {}[1,10320\,T^2)\ \cup\ [10321^4,10321\,T^2),
 \qquad\text{restricted to integers.}
\]
For $1\le q\le10319$, expanding $(q+1)^4$ gives
$(q+1)^4\le q(q^3+4q^2+6q+5)\le qT^2$. For $q=10320,10321$,
direct comparison gives $q^4<qT^2<(q+1)^4$. This proves the claim.
The first interval ends at $11{,}346{,}959{,}998{,}648{,}319$.
The last eligible even integer in the second is
$11{,}348{,}059{,}510{,}276{,}094$. Indexing the certificates by $D$
covers both intervals without assuming monotonicity in $n$.

\section{Architecture of the proof}\label{sec:arch}

Fix an even $n>50{,}000$ and write $D=D(n)$. The proof of
Theorem~\ref{thm:H1} splits at $D=2^{20}$.

\begin{enumerate}[leftmargin=1.7em,itemsep=3pt]
\item \textbf{Finite range} ($D<2^{20}$). Integer certificates for
intervals of cutoffs give a uniform lower bound for $M_D(n)$.
\item \textbf{Transfer range} ($D\ge 2^{20}$). A Dirichlet-convolution identity
expresses $M_D(n)$ as a sum over a multiplicative kernel $h_n$ evaluated against
the two auxiliary functions
\[
  A(x)=\sum_{j\le x}\frac{\mu(j)}{j},\qquad
  B(x)=\sum_{j\le x}\frac{\mu(j)}{j}\log\frac{x}{j}.
\]
The kernel has total mass $H(n)=\sum_{d\ge 1}h_n(d)\ge 1.31$. The bounds
on $A$, on $|B-1|$ and on weighted absolute sums of $h_n$ make the
error smaller than $H(n)-1$.
\item \textbf{Scalar input.} The bound on $A$ is
\begin{equation}\label{eq:scalar}
  |A(x)|\le \frac{0.03}{\log x}\qquad (x\ge 11{,}815).
\end{equation}
The transfer at a given cutoff uses this estimate only for $x\le D$.
This allows a finite-range proof without the external Riemann-hypothesis
development.
\end{enumerate}

\begin{figure}[t]
  \centering
  \includegraphics[width=\textwidth]{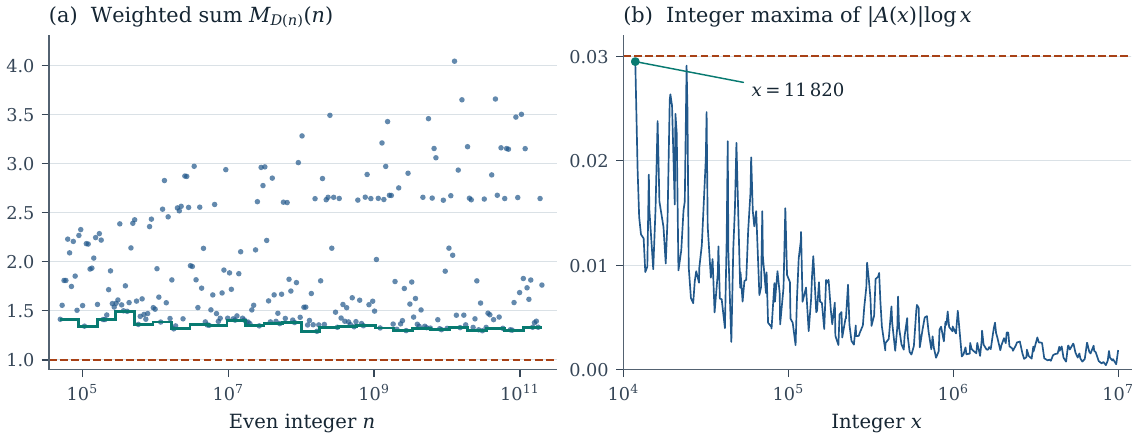}
  \caption{Numerical diagnostics. (a) The sum $M_{D(n)}(n)$ for 260 even
  integers obtained by rounding logarithmically spaced points from
  $50{,}002$ to $2\cdot10^{11}$ to the nearest even integer. Each group of
  ten consecutive samples contributes one step of the lower envelope.
  (b) Maxima of
  $|A(x)|\log x$ on the integer grid in 280 logarithmic bins from
  $11{,}815$ to $10^7$, plotted at the maximizing integers.
  The dashed lines mark $1$ and $0.03$, respectively.}
  \label{fig:checks}
\end{figure}

Figure~\ref{fig:checks} illustrates the size of the weighted sum and the scalar input.
The numerical profiles help explain the choice of constants. The proof
uses separate certified bounds.

\section{The finite range}\label{sec:finite}

\subsection{Reduction to small-prime masks}

Because $n$ is even, every $d$ with $\gcd(d,n)=1$ is odd. More generally, let
$P=2\cdot3\cdot5\cdot7\cdot11\cdot13=30{,}030$ and let $\mathcal S$ be the set of
its prime factors. Whether $d$ is coprime to the $13$-smooth part of $n$
depends only on its residue class modulo $P$, equivalently on which primes of
$\mathcal S$ divide $d$ and which divide $n$. Since $2\mid n$, the factor $2$ is
fixed, leaving $2^5=32$ possible masks
\[
  m=\{\,p\in\{3,5,7,11,13\}: p\mid n\,\}.
\]
For this mask, the small-prime test keeps the odd $d$ divisible by
none of the primes in $m$.

\subsection{Coprimality by M\"obius inversion}

The mask alone does not encode coprimality to the large prime factors of $n$.
Write $n=n_0 n_1$, where $n_0$ is $13$-smooth and $n_1$ is coprime to $P$. The
indicator of $\gcd(d,n)=1$ is expanded by M\"obius inversion over squarefree
products of primes $p\mid n_1$. For $d$ coprime to $n_0$ this gives
\[
  \mathbf 1_{\gcd(d,n)=1}
  =\sum_{\substack{e\mid n_1\\ e\mid d}}\mu(e).
\]
Each $e$ contributes a sum over multiples of $e$ weighted by $\mu(e)$.
Write $r(D)$ for the largest integer with $r(D)^3<(D+1)^2$.
As in Section~\ref{sec:cutoff}, $q(n)^4\le n<q(n)(D+1)^2$. Hence
\[
 n\le N(D):=r(D)(D+1)^2-1.
\]
Let $s=2\prod_{p\in m}p$. If $n_1$ has $k$ distinct prime factors,
$s$ times the product of the first $k$ primes above 13 is at most
$N(D)$. This gives an explicit upper bound for $k$ at each $(D,m)$.

\subsection{Integer enclosures}

We describe the independent arithmetic check in detail to make the
rounding direction explicit. It uses a different implementation from the
Lean certificates. Write $Q=10^{12}$ and $w(d)=-\mu(d)\log d/\varphi(d)$.
The Python program \texttt{weights.py} produces an integer $\hat w(d)$
such that
\[
             \hat w(d)\le Q w(d).
\]
It sets $\hat w(1)=0$ and assigns zero to every nonsquarefree $d$.
For the remaining terms the program encloses logarithms using
\[
 \log\frac{b+a}{b-a}
 =2\sum_{j\ge0}\frac{(a/b)^{2j+1}}{2j+1},
 \qquad 0\le a/b\le 1/3.
\]
The omitted tail after 20 terms is at most
$2(1/3)^{41}/(41(1-1/9))<10^{-18}$. With internal scale $10^{18}$
the lower sum rounds each term down. Adding 21 units gives an upper
bound. Write $d=2^k t$ with $1\le t<2$ and bracket $t$ on a grid of
spacing $2^{-15}$. Monotonicity gives lower and upper bounds for
$\log d=k\log 2+\log t$. The program uses the lower bound when
$\mu(d)=-1$ and the upper bound when $\mu(d)=1$, then rounds down
after scaling and dividing by $\varphi(d)$.

For fixed $s$ and $D$ let
\[
 C_e=\mu(e)\sum_{\substack{d\le D,\ e\mid d\\(d,s)=1}}\hat w(d)
 \quad\text{for squarefree }e\text{ coprime to }P .
\]
Inclusion--exclusion gives $Q M_D(n)\ge\sum_{e\mid n_1}C_e$, with
$C_e=0$ for nonsquarefree $e$. Among squarefree products of $j$ large
primes at most $\binom{k}{j}$ divide $n_1$. Start with $C_1$ and, for
each $j\ge1$, add the $\binom{k}{j}$ most negative coefficients in
that group, or all negative entries if fewer exist. Using an upper bound
for $k$ can only decrease the result. The C++ program \texttt{verify.cc}
updates these ordered groups as $D$ increases. It uses signed 64-bit
sums and guards them by bounding $\sum_{d\le D}|\hat w(d)|$ times
$6325$, an upper bound for the number of divisors of each $d\le10^7$.

For eligible $n$ we have $D\ge\lfloor n^{3/8}\rfloor\ge57$.
The smallest lower bound from this computation over the tested masks
and $57\le D\le10^7$ is $1.058463527475$. For these $D$,
$r(D)\le46415$, so $r(D)(D+1)^2\le46415\cdot10000001^2<2^{63}$.

\subsection{The Lean certificates and coverage}

The formal proof has to verify the rounding rule and the loss from each
class of divisors inside Lean. One device used in
\texttt{GoldbachIntegerWeights} is to choose a positive integer $b$
and compute $\ell=\lfloor\log_2(d^b)\rfloor$ by integer arithmetic.
Then
\[
       (\ell/b)\log 2\le\log d<((\ell+1)/b)\log 2 .
\]
Together with directed rational bounds for $\log 2$ this gives a lower
weight with the appropriate sign. The choice of $b$ and the scale can
depend on the certificate. A further conservative step can replace a
nonnegative term by zero.

The formalization can also avoid sorting all the coefficients. Suppose
$S$ is the unknown set of selected divisors from a finite group $U$,
$|S|\le a$, and $c_e$ are the integer coefficients for that group.
For any integer threshold $t\ge0$,
\[
       -\sum_{e\in S} c_e \le at+\sum_{e\in U}\max(0,-c_e-t).
\]
Indeed each selected term costs at most $t$ plus its positive excess,
and summing excesses over $U$ gives an upper bound. This is
\texttt{GoldbachLossBudget.charge\_subset}.
Taking $a=\binom{k}{j}$ for the group of products of $j$ primes gives
a check that does not require knowing $n_1$. It suffices to locate the
indices at which a threshold can be exceeded and bound the remaining
terms uniformly. For example, for $15{,}000\le D\le16{,}383$ the
certificate keeps 160 such divisor indices in addition to the base row.

The finite development groups cutoff intervals into successively
larger ranges. The root declaration
\texttt{GoldbachFiniteBelow1048576.finite} joins the low cutoffs to the
remaining intervals, with final cutoff $1{,}048{,}575$. Its statement
applies to both intervals in Section~\ref{sec:cutoff}. The historical
platform packaging uses 21 files, including intermediate reductions.
The arithmetic check above provides a separate comparison over a larger
range.

The interface to the transfer is the hypothesis
\texttt{FiniteBelow 1048576}, a function that returns $M_{D(n)}(n)>1$ for every
eligible $n$ with $D(n)<2^{20}$. This gives the finite case needed in
the proof of Theorem~\ref{thm:H1}.

\section{The convolution transfer}\label{sec:transfer}

\subsection{Factorization of the target weight}

Define the arithmetic function
\[
  a_n(d)=\begin{cases}
    \mu(d)/\varphi(d), & \gcd(d,n)=1,\\
    0, & \text{otherwise},
  \end{cases}
\]
so that $M_D(n)=-\sum_{d\le D}a_n(d)\log d$. The function $a_n$ is
multiplicative. The formalization exhibits a factorization
\begin{equation}\label{eq:factor}
  a_n=u*h_n,\qquad u(d)=\frac{\mu(d)}{d},
\end{equation}
where $*$ is Dirichlet convolution \cite{tenenbaum,montgomery} and $h_n$ is a
multiplicative kernel depending on $n$, determined by
\begin{equation}\label{eq:kernel}
  h_n=a_n*\iota,\qquad \iota(d)=\frac1d,
\end{equation}
so that $h_n(d)=\frac1d\sum_{b\mid d}b\,a_n(b)$. The identity
\eqref{eq:factor} follows from $u*\iota=\eps$, where the convolution
identity $\eps$ satisfies $\eps(1)=1$ and $\eps(d)=0$ for $d>1$. Indeed
\[
  (u*\iota)(d)=\frac1d\sum_{b\mid d}\mu(b)=\eps(d),
\]
since $\sum_{b\mid d}\mu(b)$ vanishes for $d>1$. In Lean the kernel is the
term \texttt{twist (zeta * scaledTarget n)} and the identity
\eqref{eq:factor} is \texttt{factorization}.

Concretely, $h_n(d)$ is nonzero for every $d\ge1$ and is given explicitly by
\[
  h_n(d)=\frac1d\prod_{p^e\parallel d}\begin{cases}
    1, & p\mid n,\\[2pt]
    -\,(p-1)^{-1}, & p\nmid n,
  \end{cases}
\]
which makes the Euler product in Section~\ref{sec:mass} explicit.

\subsection{Reindexing the logarithmic sum}

For an arithmetic function $f$ put
$A_f(x)=\sum_{j\le x}f(j)$ and
$B_f(x)=\sum_{j\le x}f(j)\log(x/j)$. For $u=\mu/\mathrm{id}$ these are the
functions $A$ and $B$ of Section~\ref{sec:arch}. The Lean theorem
\texttt{mainTerm\_eq\_tsum} gives
\begin{equation}\label{eq:tsum}
  M_D(n)=\sum_{k\ge1}h_n(k)\left[
  B\!\left(\frac{D}{k}\right)-\log D\cdot A\!\left(\frac{D}{k}\right)\right].
\end{equation}
Writing $d=jk$ in \eqref{eq:factor} and using
$\log(D/(kj))-\log D=-\log(jk)$, identity \eqref{eq:tsum} follows by reindexing
over $k$ and $j\le D/k$. The sum is finite because $A$ and $B$ vanish for
arguments below $1$. Subtracting the full kernel mass, however, introduces
an infinite tail.

\subsection{The kernel mass}\label{sec:mass}

We shall need the two kernel moments
\[
  H(n)=\sum_{d\ge1}h_n(d),\qquad
  J(n)=\sum_{d\ge1}|h_n(d)|\sqrt{d}.
\]
Both series converge absolutely. From the explicit formula for $h_n$,
$|h_n(p^e)|=p^{-e}$ for $p\mid n$ and $|h_n(p^e)|=p^{-e}(p-1)^{-1}$ for
$p\nmid n$, so
\[
  J(n)=\prod_{p\mid n}\left(1+\frac{p^{-1/2}}{1-p^{-1/2}}\right)
  \prod_{p\nmid n}\left(1+\frac{(p-1)^{-1}p^{-1/2}}{1-p^{-1/2}}\right)<\infty,
\]
where the first product is finite and the second converges because
$(p-1)^{-1}p^{-1/2}=O(p^{-3/2})$.

Since $h_n$ is multiplicative, $H(n)$ is an Euler product, and the local factors
can be read off from the explicit formula. For $p\nmid n$ the factor is
\[
  1+\sum_{e\ge1}h_n(p^e)
  =1-\frac{1}{p-1}\sum_{e\ge1}\frac{1}{p^{e}}
  =1-\frac{1}{(p-1)^2},
\]
while for $p\mid n$ it is
$1+\sum_{e\ge1}p^{-e}=1+\frac{1}{p-1}=\frac{p}{p-1}$. Hence
\begin{equation}\label{eq:Hprod}
  H(n)=\prod_{p\mid n}\frac{p}{p-1}\;\prod_{p\nmid n}
  \left(1-\frac{1}{(p-1)^2}\right).
\end{equation}
For even $n$ the factor at $p=2$ equals $2$, and for odd $p$,
\[
  \frac{p}{p-1}-\left(1-\frac{1}{(p-1)^2}\right)
  =\frac{1}{p-1}+\frac{1}{(p-1)^2}
  =\frac{p}{(p-1)^2}>0 .
\]
Therefore
\begin{equation}\label{eq:H}
  H(n)\ \ge\ 2\prod_{p>2}\left(1-\frac1{(p-1)^2}\right)=2C_2\ \ge\ 1.31\qquad(n\ \text{even}),
\end{equation}
where $C_2$ is the twin-prime constant. Equality in the first inequality
holds for powers of two. For the last inequality, let $P_N$ be twice
the product over odd primes up to $2N+1$. Direct rational computation
checks $1.31+67/(200N)\le P_N\le1.34$ at $N=19$.
The loss in passing to $P_{N+1}$ is at most $1.34/(4(N+1)^2)$,
which is bounded by $67/(200N)-67/(200(N+1))$. Induction and passage
to the limit prove the claim.

Write $W=\sum_{k\ge1}|h_n(k)|$, $H=H(n)$ and $J=J(n)$.
A related product comparison gives
\begin{equation}\label{eq:W}
       1.31^2 W\le 3.75H,\qquad W\le 10(H-1).
\end{equation}
Indeed the local factor of $(2C_2)^2W/H$ at 2 is 4. At odd $p$,
write $v=(p-1)^{-2}$. The factor is $(1-v)^2$ if $p\mid n$ and
$1-v^2$ otherwise. Both are at most 1, and at 3 they are at most
$15/16$. This gives the first bound. The second follows from
$H\ge1.31$.

\subsection{A uniform convolution estimate}\label{sec:budget}

Fix $D=D(n)\ge 2^{20}$ and assume \eqref{eq:scalar} up to $D$.
Put $K=49152$. The small-argument tables give
\begin{align*}
 \sqrt y\,|A(y)| &\le 0.56 && (4\le y\le K),\\
 \sqrt y\,|A(y)| &\le\sqrt2,\qquad
 \sqrt y\,|B(y)-1|\le1 &&(0<y\le K).
\end{align*}
Two refinements let us use these estimates with little loss.

\paragraph{Smoothing.}
For $0<y\le D$ we have
\begin{equation}\label{eq:B}
 |B(y)-1|\le y^{-1/2}+0.0035.
\end{equation}
For $y\le K$ this is immediate. For $y\ge K$ put
$S(t)=\sum_{j\le t}(-1)^{j-1}/j$. The identity
\[
 (\log 2)(B(y)-1)=
 \int_1^y A(y/t)(\log 2-S(t))\,\frac{dt}{t}
\]
follows by expanding the finite sums. Indeed, convolving
$\mu(j)/j$ with $(-1)^{j-1}/j$ gives the difference of the point masses
at 1 and 2, whose logarithmically weighted sum is $\log 2$ for $y\ge2$.
The alternating-series remainder gives
$|\log 2-S(t)|\le 2/(3t)$ for $t\ge1$. For instance, with
$m=\lfloor t\rfloor$, its absolute value is
$\int_0^1 z^m/(1+z)\,dz\le 1/(2m+1)\le 2/(3t)$,
using $1+z\ge2\sqrt z$.
The tables and \eqref{eq:scalar} give the envelope
$|A(x)|\le0.00281+0.56/\sqrt{x}+1.72/x$ for $0<x\le D$,
by splitting at 4 and $K$. Integration therefore bounds
$(\log 2)|B(y)-1|$ by
\[
 \frac23\left(0.00281+\frac{1.12}{\sqrt y}
                       +\frac{1.72\log y}{y}\right).
\]
Using $\sqrt y\ge220$ and $(\log y)/\sqrt y\le0.051$ gives
\eqref{eq:B}, as in \texttt{GoldbachScalarEnvelope.allB\_to}.

\paragraph{Summing the small-argument loss.}
Set $I(y)=1/\log y$ for $y\ge K$ and zero otherwise. Define
$c(y)$ to be $1.87$ for $0<y<1$, $0.46$ for $1\le y<2$ and zero
for $y\ge2$. Then for $0<y\le D$,
\[
 |A(y)|\le
 \frac{0.56+c(y/2)/\sqrt2-c(y)}{\sqrt y}+0.03 I(y).
\]
For $y<4$ this follows by inspecting the four intervals cut out by
$1,2,3$, using $A(y)=0,1,1/2,1/6$, respectively. For larger $y$
use the small-argument table or \eqref{eq:scalar}.
Since $n$ is even, $h_n(2k)=h_n(k)/2$.
On multiplying the correction term for $y=D/k$ by $|h_n(k)|$ and
summing, its contribution is proportional to
$\sum_{k\ge1}(P_{2k}-P_k)\le0$, where
$P_k=|h_n(k)|\sqrt{k}\,c(D/k)\ge0$ and $\sum P_k\le1.87J$.

Suppose now that $\log D\,I(D/r)\le U+V\sqrt r$ for $r\ge1$.
Writing $\beta=(1+0.56\log D)/\sqrt D$, subtracting $H$ from
\eqref{eq:tsum} and using the preceding bounds gives
\begin{equation}\label{eq:budget}
 |M_D(n)-H|\le J\beta+W(0.0035+0.03U)+0.03 VJ .
\end{equation}
This is the estimate in \texttt{GoldbachDyadicMoment.convolutionBoundTo}.
The cancellation above explains why $0.56$ suffices even though the
pointwise estimate $\sqrt y\,|A(y)|\le0.56$ fails at $y=1$.

\subsection{The transition window}\label{sec:window}

For $2^{20}\le D\le 1.9\times10^6$ we may take
$U=14.5/10.7$ and $V=0$, since $\log D\le14.5$ and $\log K>10.7$.
By \eqref{eq:W} the $W$ term in \eqref{eq:budget} is then at most
$0.0965H$. To estimate $J\beta$ the formalization divides the
window into five intervals
\begin{gather*}
  {}[1{,}048{,}576,\,1{,}080{,}000],\quad
  {}[1{,}080{,}000,\,1{,}200{,}000],\quad
  {}[1{,}200{,}000,\,1{,}430{,}000],\\
  {}[1{,}430{,}000,\,1{,}750{,}000],\quad
  {}[1{,}750{,}000,\,1{,}900{,}000],
\end{gather*}
and on each interval verifies the two inequalities
\begin{align*}
  (D+1)^{4/57}\,\frac{1+0.56\log D}{\sqrt D}&\le 0.0229,\\
  (D+1)^{4/75}\,\frac{1+0.56\log D}{\sqrt D}&\le 0.0183,
\end{align*}
by combining a rational bound for $\log D$ with kernel-checked integer
inequalities of the form $a^{32}\le 2^k$ for explicit integers $a$ and $k$. This
is the content of \texttt{GoldbachMomentShape.bounds}.

The Euler-product bounds of \texttt{GoldbachMixedMoments.moments} give
\begin{align*}
 J &\le (D+1)^{4/57}\min\{24.5H,\ 8.3H^2,\ 4.35H^3\},\\
 J &\le (D+1)^{4/75}\,3.35H^4.
\end{align*}
Here is how the four constants arise. Consider the normalized moment
$J/(H^{t+1}n^{1/a})$, with $a=38$ for $t=0,1,2$ and $a=50$ for $t=3$.
For odd primes define
\[
 F_p=\frac{1+1/((p-1)(\sqrt p-1))}{1-1/(p-1)^2},
 \qquad G_{p,a}=\frac{1+1/\sqrt p}{p^{1/a}},
 \qquad R_p=\frac{p-2}{p-1}.
\]
By the products for $J$ and $H$, the local factor of $J/(H n^{1/a})$
is $F_p$ if $p\nmid n$, and is bounded by $G_{p,a}$ if $p\mid n$.
At 2 we always use $G_{2,a}$. Moreover
$H^{-1}=(2C_2)^{-1}\prod_{p\mid n,\ p>2}R_p$.
Consequently
\[
 \frac{J}{H^{t+1}n^{1/a}}\le
 \frac{15}{14}\,G_{2,a}
 \left(\frac{100}{131}\right)^t
 \prod_{2<p\le1024}\max\{F_p,G_{p,a}R_p^t\},
\]
where the product is over primes. To bound the omitted tail,
$G_{p,a}\le1$ and $F_p\le1+2p^{-3/2}$ for $p>1024$.
For $b(x)=1-2/\sqrt x$ we have
$(1+2p^{-3/2})b(p-2)\le b(p)$ by integrating $b'(x)=x^{-3/2}$
over $[p-2,p]$. Thus the product over all omitted odd primes is at
most $1/b(1023)\le15/14$. For the finite product the computation
rounds each root down and each maximum up on a grid of spacing $10^{-6}$.
Section~\ref{sec:verify} gives the numerical bounds. Finally
$n^{3/4}\le n/q(n)<(D+1)^2$ gives the exponents $4/57$ and $4/75$.

Put $j=J\beta$. To finish the comparison, use the following bound in
each indicated range, as in \texttt{GoldbachMixedBudget.positive}.
\[
\begin{array}{c|c}
 \text{range of }H&\text{upper bound for }j\\ \hline
 {}[1.31,1.65]&0.0183\cdot3.35 H^4\\
 {}[1.65,1.91]&0.0229\cdot4.35 H^3\\
 {}[1.91,2.95]&0.0229\cdot8.3 H^2\\
 {}[2.95,\infty)&0.0229\cdot24.5 H
\end{array}
\]
For each of the first three rows, adding $0.0965H-(H-1)$ to the
upper bound gives a convex function negative at both endpoints. In
the last row the resulting function is decreasing and negative at
$2.95$. Thus $j+0.0965H<H-1$, and \eqref{eq:budget} yields $M_D(n)>1$.

\subsection{Larger cutoffs}\label{sec:large}

For completeness we give the remaining comparisons using the local
form of the transfer. They apply whenever \eqref{eq:scalar} is known
through $D$. In addition to the cubic bound above,
\texttt{GoldbachMiddle.moment\_cutoff} gives
$J\le38(H-1)(D+1)^{4/57}$. For example, putting $u=1/H$,
the first three moment bounds amount to bounding
$J/[H(D+1)^{4/57}]$ by the minimum of $24.5$, $8.3/u$ and
$4.35/u^2$. This minimum is at most $38(1-u)$ for
$0<u\le100/131$. Use the constant up to $u=0.35$, the linear
denominator up to $u=0.6$ and the quadratic denominator thereafter.
The last comparison uses the minimum of $u^2(1-u)$ at an endpoint
of $[0.6,100/131]$.
For $1.9\cdot10^6\le D\le10^9$ use the following constants from
\texttt{GoldbachLowerCutoff}.
\[
\begin{array}{c|rrr}
 D & L & b & w\\ \hline
 {}[1{,}900{,}000,2^{21}]&14.6&0.704&0.0971\\
 {}[2^{21},4\cdot10^6]&15.3&0.675&0.1014\\
 {}[4\cdot10^6,5\cdot10^6]&15.5&0.533&0.13165\\
 {}[5\cdot10^6,10^7]&16.2&0.504&0.1362\\
 {}[10^7,10^9]&21&0.4&0.14
\end{array}
\]
In each row $\log D\le L$, $38(D+1)^{4/57}\beta<b$ and
$3.75(0.0035+0.03L/10.7)\le1.31^2 w$. The middle expression decreases
in this range, as one sees by logarithmic differentiation. Taking
$U=L/10.7$, $V=0$ bounds \eqref{eq:budget} by
\[
   \min\{b(H-1),\,b(4.35/38)H^3\}+wH.
\]
For $1.31\le H\le1.5$ the cubic alternative is less than $H-1$ by
convexity and the two endpoint checks. For $H\ge1.5$ use the linear
alternative and $b+3w<1$.

For $10^9\le D\le10^{12}$, use $L=28$ and $b=0.15$. The second
bound in \eqref{eq:W} makes the total loss at most
$[0.15+10(0.0035+0.03\cdot28/10.7)](H-1)<H-1$.
For $D\ge10^{12}$ split at $r=\sqrt D$. Below this point
$\log D\, I(D/r)\le2$, and above it $\sqrt r\ge D^{1/4}$.
Thus $U=2$ and $V=\log D/(10.7D^{1/4})$ suffice.
The two estimates of \texttt{GoldbachLargeError.large\_losses} are
\[
 J\frac{8+1.5\log D}{\sqrt D}\le\frac{H-1}{5},\qquad
 J\frac{\log D}{2500D^{1/4}}\le\frac{H-1}{50}.
\]
They give a total loss of at most
$[0.4/5+10(0.0035+0.06)+75/(10.7\cdot50)](H-1)<H-1$.
This completes the transfer from the scalar estimate.

\section{Explicit arithmetic inputs}\label{sec:inputs}

\subsection{Mertens certificates}

Let $M(m)=\sum_{k\le m}\mu(k)$. Building on the RSBounds library \cite{rsbounds},
the development uses the explicit bound
\begin{equation}\label{eq:mertens}
  10^6\,M(m)^2\le 326041\,m\qquad (33\le m\le 10^9),
\end{equation}
equivalently $|M(m)|\le 0.571\sqrt m$. We follow the formulation of
Helfgott and Claude in \texttt{RSBounds.MoebiusInputs} \cite{rsbounds}.
Since $326041=571^2$, the kernel can check the inequality using integer
arithmetic. After an initial range, a list of $3{,}816$ endpoint values
links $3{,}815$ consecutive intervals. The checker verifies the internal
inequalities as well as the terminal value on each interval. In the local
build the generator produced 239 groups of certificates, a checker and
an assembly module. Regenerating the 241 source files reproduced their
recorded hashes.

\subsection{Chebyshev certificates}

The second finite input is
\begin{equation}\label{eq:chebyshev}
  |\psi(x)-x|\le \tfrac45\sqrt x\qquad (1500\le x\le 10^{10}),
\end{equation}
proved here for the finite range by a certificate computation using
RSBounds and arithmetic routines from the ternary Goldbach project
\cite{rsbounds,ternary}. The original computation used 955 generated
modules. Joining their endpoint states gives the real-variable bound
\eqref{eq:chebyshev} in \texttt{GoldbachPsiCompleted.cert}.

\subsection{From the arithmetic inputs to the scalar estimate}

The scalar estimate \eqref{eq:scalar} is a known result of
Ramar\'e \cite[Cor.~1.4 and the bound immediately following it]{ramare}.
The Lean argument follows the RSBounds formalization \cite{rsbounds}.
The essential property for the bounded theorem is locality.
For $11{,}815\le x<10^9+1$ the proof uses the small-range certificate
through $600{,}000$ and the Mertens estimate \eqref{eq:mertens} in the
remaining range. The interval argument in
\texttt{GoldbachFinitePsiRange.log\_bound} extends the result to
$x<10^{10}+1$ using five consecutive cells and the finite Chebyshev
bound. Each cell needs values of $\psi$ only through the certified
upper limit. The real-variable conclusion follows from the integer
inequality $|A(m)|\log(m+1)\le0.03$ by taking $m=\lfloor x\rfloor$.
This also accounts for the open upper endpoints in the argument.

\begin{theorem}[Unconditional bounded range]\label{thm:bounded}
For every even $n>50{,}000$ with $D(n)\le 10^{10}$ one has $M_{D(n)}(n)>1$.
Consequently the inequality holds for every even
$50{,}000<n\le N_0:=464{,}158{,}800{,}092{,}831{,}760{,}004{,}641{,}587$.
No step in the proof of this theorem depends on the Riemann hypothesis.
\end{theorem}

\begin{proof}
If $D(n)<2^{20}$ apply the finite certificate. Otherwise the local
transfer in Section~\ref{sec:transfer} applies with the preceding scalar
estimate. To verify the endpoint even across the jumps of $q(n)$, put
$U=10^{10}$, $r=4{,}641{,}587$ and $q=q(n)$. Integer comparison gives
\[
 N_0=(r+1)(U+1)^2-1,\qquad r^3+4r^2+6r+5\le(U+1)^2.
\]
For $q\ge r+1$ we have $n\le N_0<q(U+1)^2$. For $q\le r$,
$n<(q+1)^4\le q(q^3+4q^2+6q+5)\le q(U+1)^2$.
Either way $D(n)\le U$. The corresponding Lean theorems are
\texttt{GoldbachFiniteEndgame.through\_cutoff} and
\texttt{GoldbachFiniteEndgame.natural}.
\end{proof}

\paragraph{The full range.}
For $x\ge e^{22}$ we use the large-argument case of Schoenfeld's
estimate under the Riemann hypothesis \cite{schoenfeld,schlean},
\[
 |\psi(x)-x|<\frac{\sqrt x\log^2 x}{8\pi}
            \le 0.0077629\frac{x}{\log x}.
\]
The second comparison follows by checking $(\log x)^3/\sqrt{x}$ at
$e^{22}$ and using its decrease thereafter.
The Lean theorem \texttt{GoldbachChebyshevCard.ramare\_of\_psiCert}
combines this estimate with \eqref{eq:mertens}, \eqref{eq:chebyshev},
the small-range certificate and two further von Mangoldt weighted-sum
bounds in RSBounds. It supplies \eqref{eq:scalar} without a cutoff.
The Riemann hypothesis is
supplied as an explicit argument \texttt{rh : RiemannHypothesis} to the theorem
\texttt{GoldbachRHOriginal.card}, whose statement is
\[
  \texttt{RiemannHypothesis}\ \longrightarrow\ \texttt{H1}.
\]
The final declaration applies this to \texttt{riemannHypothesis}, a theorem
exported by a port of an upstream Lean development.

\subsection{The ported Riemann-hypothesis development}

We use the compact edition of Levent Alp\"oge's formalization with
Claude \cite{alpoge}, which includes the generalized Riemann hypothesis
for Dirichlet $L$-functions. The H1 application uses its exported
theorem \texttt{riemannHypothesis : RiemannHypothesis} for the Riemann
zeta function. Sutherland's verification \cite{sutherland} concerns the
upstream edition. Our port to the toolchain in Table~\ref{tab:versions}
changes 174 of the 794 Lean modules in the import closure of
\texttt{Main}. We checked the source hashes before and after applying
the compatibility patch.

\begin{proof}[Proof of Theorem~\ref{thm:H1}]
Apply the conditional theorem \texttt{GoldbachRHOriginal.card} to
the imported proof of the Riemann hypothesis. This yields
\texttt{GoldbachCompactRH.card}. To see how the two branches fit
together, use Section~\ref{sec:finite} when
$D(n)<2^{20}$. For the remaining cutoffs the full scalar estimate
above supplies the hypothesis of the transfer in
Section~\ref{sec:transfer}. In both cases $M_{D(n)}(n)>1$.
\end{proof}

\section{Formal verification}\label{sec:verify}

\subsection{Toolchain and revisions}

Table~\ref{tab:versions} records the environment for the original Lean
development and the historical platform checks.

\begin{table}[htbp]
\centering
\caption{Pinned toolchain and library revisions used for the reported checks.}
\label{tab:versions}
\begin{tabular}{@{}ll@{}}
\toprule
Component & Revision \\
\midrule
Lean \cite{lean4} & \texttt{leanprover/lean4:v4.33.1} \\
Mathlib \cite{mathlib,mathlibpaper} & \texttt{0df444a360eaa60ab8c11dca51a86af692955474} \\
Formal conjectures & \texttt{9097e2f90e66d2f6244209cb1c07f7120d17ec53} \\
Left to Solve checker \cite{oma} & \texttt{23e87db405465498ddc674904f9b2640ded11096} \\
Compact RH source \cite{alpoge} & \texttt{72fead102f663d5c7a407964a13dc0cf9d977207} \\
\bottomrule
\end{tabular}
\end{table}

\subsection{Axiom audit}

Table~\ref{tab:axioms} summarizes the transitive dependencies reported by
\texttt{\#print axioms}. For each declaration the reported set is
$\mathcal{A}=\{\texttt{propext},\texttt{Classical.choice},\texttt{Quot.sound}\}$.
It includes neither \texttt{sorryAx} nor any additional axiom.

\begin{table}[htbp]
\centering
\caption{Axiom footprints of the reported declarations.}
\label{tab:axioms}
\begin{tabular}{@{}llc@{}}
\toprule
Declaration & Role & Axioms \\
\midrule
\texttt{riemannHypothesis} & Ported RH proof & $\mathcal{A}$ \\
\texttt{GoldbachRHOriginal.card} & H1 from RH & $\mathcal{A}$ \\
\texttt{GoldbachCompactRH.card} & Full H1 & $\mathcal{A}$ \\
\texttt{GoldbachFiniteEndgame.through\_cutoff} & $D\le 10^{10}$ & $\mathcal{A}$ \\
\texttt{GoldbachFiniteEndgame.natural} & $n\le N_0$ & $\mathcal{A}$ \\
\bottomrule
\end{tabular}
\end{table}

\subsection{Replays and independent checks}

In the original environment, LeanChecker replayed the modules
\texttt{New.Main}, \texttt{Main} and \texttt{GoldbachCompactRH}
against previously built imports. Each invocation exited with status 0.

On 19 December 2026 we also compared the file defining H1 with the
pinned upstream reduction \cite{oma}. The two files matched byte for
byte. We recompiled the root with an additional declaration
\texttt{ExactGoldbachH1}. This declaration has the expanded formula
of Theorem~\ref{thm:H1} as its type and uses
\texttt{GoldbachCompactRH.card} directly as its proof term. Lean
reported the same three axioms. LeanChecker then replayed this newly
compiled root successfully. These runs reused the compiled imports.
Appendix~\ref{app:commands} identifies the corresponding records.

Outside Lean, \texttt{weights.py} and \texttt{verify.cc} gave the lower
bound $1.058463527475$ at $D=591$, $\gcd(n,30030)=2$.
This is the least of the certified bounds in the independent check,
which may fall below the least value attained by $M_{D(n)}(n)$.
For the three rational product bounds using 38th roots over the
171 odd primes through 1024, a separate exact calculation gave upper
roundings $24.063325$, $8.276695$ and $4.321187$. The required bounds
were $24.5$, $8.3$ and $4.35$, respectively. The analogous fourth
product, using 50th roots, rounded upwards to $3.313090<3.35$.

\paragraph{Numerical illustration.}
The minimum among the 260 samples in Figure~\ref{fig:checks}(a) was
approximately $1.29219613$ at $n=164{,}694{,}098$. In panel (b) the
largest computed integer-grid value was about $0.02949577$ at
$x=11{,}820$. For real $x$ in $[m,m+1)$, $A(x)=A(m)$, so the
supremum on that interval is $|A(m)|\log(m+1)$. Comparing these
one-sided limits and the right endpoint $10^7$ gave an estimated
supremum of $0.02949604$ on $[11{,}815,10^7]$ as
$x$ approaches $11{,}821$ from the left. These are floating-point diagnostics. The certified
real-variable bound is \eqref{eq:scalar}.

\subsection{Platform checks}\label{sec:platform}

An early single-file version of the transfer received a successful
local checker verdict. In a later replay one attempt reached a memory
guard of 14,000 MiB. A sequential attempt failed to reduce
\texttt{decide} on the three rational product comparisons above.
The independent arithmetic check confirms the inequalities. The reason
for the kernel reduction failure remains unresolved.
A segmented version with different source bytes passed a separate
local check in about 27 minutes, with peak resident memory of about
11.1\,GiB. Further splitting was needed for the 6\,GiB submission
limit.

On 17 December 2026 the upstream repository merged the root
reduction in
\href{https://github.com/lefttosolve2/open-math-agents/pull/191335}{PR~\#191335}.
On 19 December the two follow-up submissions
\href{https://github.com/lefttosolve2/open-math-agents/pull/308227}{\#308227}
and
\href{https://github.com/lefttosolve2/open-math-agents/pull/308252}{\#308252}
were still open. The problem card \cite{lts} continued to report
\texttt{solved: false}. The merged reduction decomposes H1 into
subgoals. Platform acceptance of the complete proof was still pending
at that date.

\section{Discussion and limitations}\label{sec:limits}

\paragraph{Mathematical scope.}
H1 controls the main term of a short-divisor decomposition. H2 controls
the error in replacing the restricted prime sums by their expected
values. The present proof makes no claim about H2 or subsequent steps
in the Goldbach reduction.

\paragraph{Dependence on external work.}
The full Lean declaration has no hypothesis left to discharge.
Its derivation uses an external formalization of RH. Our checks cover
the specific port and its use in H1 as described above. We make no
claim to an independent proof of RH. Theorem~\ref{thm:bounded} gives a
separate range that does not use the port.

\paragraph{Reproducibility.}
A hash comparison establishes file identity. Replaying a root
checks its compiled declarations relative to the loaded imports.
A clean source build must also reconstruct the finite certificates,
Chebyshev and Mertens computations, analytic estimates and the port
of the RH development. The root checks in Section~\ref{sec:verify}
alone cannot certify that a fresh environment reproduces every
dependency. Appendix~\ref{app:commands} distinguishes the corresponding
procedures.

\paragraph{Reusable argument.}
For a multiplicative family $a_n$, convolution with $d\mapsto1/d$
gives \eqref{eq:tsum} for the associated logarithmic weight.
To use the same lower-bound argument one needs control of the
analogue of $H$, of the absolute sums $W,J$, and of the correction
under doubling. In the present setting the last step depends on
evenness through $h_n(2k)=h_n(k)/2$.

\section*{Acknowledgements and use of AI}

The problem and parent reduction come from Left to Solve and
\texttt{@nisbenz} \cite{lts,oma}. We acknowledge the contributions of
Helfgott and the RSBounds project \cite{rsbounds}, Reams and the
ternary Goldbach project \cite{ternary}, Sutherland's formalization
of Schoenfeld's estimate \cite{schlean}, and the compact edition of
Alp\"oge's proof with Claude \cite{alpoge}. Their work supplies
external inputs to the present application.

GPT assisted in organizing the initial manuscript. OpenAI Codex assisted
with revision, the comparison with the Lean sources, numerical checks
and the preparation of verification materials. The evidence for the
theorems consists of the formal declarations and their recorded checks.

\appendix
\section{Lean declarations}\label{app:lean}

The following transcription shows the type of H1 with ASCII names
for the logical and arithmetic symbols. The reduction imports and
namespace are omitted.

\begin{lstlisting}
def H1 : Prop :=
  forall n : Nat, 50000 < n -> Even n ->
    (1 : Real) <
      -(Finset.sum
          ((Finset.Icc 1 (Nat.sqrt (n / Nat.sqrt (Nat.sqrt n)))).filter
            (fun d => Nat.Coprime d n))
          (fun d => (ArithmeticFunction.moebius d : Real) *
            Real.log (d : Real) / (Nat.totient d : Real)))
\end{lstlisting}

The all-range root applies the imported theorem directly.

\begin{lstlisting}
theorem GoldbachCompactRH.card :
    OMA.R_GoldbachConjecture_goldbach_R2_H2_R1.H1 :=
  GoldbachRHOriginal.card riemannHypothesis
\end{lstlisting}

\needspace{9\baselineskip}
\noindent\begin{minipage}{\linewidth}
The bounded theorem uses the cutoff bound explicitly.
\begin{lstlisting}
theorem GoldbachFiniteEndgame.through_cutoff {n : Nat}
    (hn : 50000 < n) (he : Even n) (hi : cutoff n <= 10^10) :
    1 < GoldbachMiddle.mainTerm n := by
  by_cases small : cutoff n < 1048576
  . exact GoldbachFiniteBelow1048576.finite n hn he small
  . exact GoldbachTenBillionVerified.positive hn he (le_of_not_gt small) hi
\end{lstlisting}
\end{minipage}

\needspace{9\baselineskip}
\noindent\begin{minipage}{\linewidth}
The companion theorem discharges the bound on the cutoff.
\begin{lstlisting}
theorem natural {n : Nat}
    (hn : 50000 < n) (he : Even n)
    (hi : n <= 464158800092831760004641587) :
    1 < GoldbachMiddle.mainTerm n := by
  apply through_cutoff hn he
  exact GoldbachCutoffEndpoints.upper (r := 4641587) (by omega)
    (by norm_num; omega) (by decide +kernel)
\end{lstlisting}
\end{minipage}
\section{A guide to the verification materials}\label{app:commands}

\RepositoryLink
The companion project documents its environment and build procedure
in \texttt{README.md}. To find the modules for a particular estimate
and the entry points for replay, see \texttt{docs/PROOF-MAP.md}.

\paragraph{What statement was checked?}
Compare the expanded statement in Appendix~\ref{app:lean} with the
pinned reduction \cite{oma}. The file \texttt{evidence/lean-root.txt}
records the printed H1 definition, the axiom dependencies and the
root replay. In the original compiled environment the replay command is
\begin{lstlisting}[language=bash]
leanchecker -v GoldbachCompactRH
\end{lstlisting}
This command requires the prior module build and the correct Lean
search path. The instructions in the project distinguish the available
replay procedure from a build of all upstream sources.

\paragraph{How can the sources be checked?}
Use a fresh copy of the project on Linux with
Python 3.10 or later and a working Lean toolchain manager. The
build instructions are in \texttt{lean/README.md}. From the project
root, the two entry points can be built and replayed as follows.
\begin{lstlisting}[language=bash]
(
  cd lean
  python3 build.py --verify-only
  lake exe cache get
  python3 build.py -j 1 --replay GoldbachCompactRH
  python3 build.py -j 1 --replay GoldbachFiniteEndgame
)
\end{lstlisting}
The first Python command compares the module inventory, imports and
source hashes. It does not run Lean. The subsequent builds target
the full and the bounded results respectively. The driver reuses
previously built common modules. Both builds are substantial. In
particular, the original root replay used previously built imports,
whereas these commands start from the reconstructed project layout.
The project documentation records which checks have completed.

\paragraph{Can the constants be checked separately?}
The following commands check the
cutoff intervals and the four product bounds in exact arithmetic,
then show a route from the full theorem to the finite branch through
the import graph.
\begin{lstlisting}[language=bash]
python3 checks/check_constants.py
python3 checks/trace.py GoldbachCompactRH GoldbachFiniteBelow1048576
\end{lstlisting}
Compare the first result with \texttt{evidence/constants.txt}.
The option \texttt{--fractions} prints the exact numerators and
denominators of the four products. An import path identifies files
to inspect. It is not a proof-term dependency calculation.

\paragraph{Does the independent arithmetic check reproduce?}
Run the following in a shell from the project root, using Python~3
and a C++17 compiler with OpenMP.
\begin{lstlisting}[language=bash]
work=$(mktemp -d)
python3 checks/weights.py 10000000 > "$work/weights.txt"
g++ -O2 -std=c++17 -fopenmp checks/verify.cc -o "$work/verify"
OMP_NUM_THREADS=4 "$work/verify" 10000000 "$work/weights.txt"
\end{lstlisting}
Compare the numerator, denominator, cutoff and mask with
\texttt{evidence/finite.txt}. To test only the Lean finite range,
replace both occurrences of \texttt{10000000} by \texttt{1048575}.

\paragraph{How were the plots obtained?}
In the same shell, run
\begin{lstlisting}[language=bash]
g++ -O2 -std=c++17 checks/profiles.cc -o "$work/profiles"
(cd "$work" && ./profiles)
\end{lstlisting}
Compare the resulting \texttt{samples.csv} and \texttt{envelope.csv}
with the files of the same names in \texttt{evidence/}, allowing for
roundoff. The corresponding summary is \texttt{evidence/profiles.txt}.
The plotting script \texttt{checks/plot.py} reads the stored CSV files
and uses NumPy and Matplotlib to create \texttt{fig\_checks.pdf}.
These computations do not enter the Lean proof.


\end{document}